\documentclass[11pt]{amsart}
\usepackage[utf8]{inputenc}
\usepackage{lmodern}
\usepackage{amsmath,amssymb,amsfonts,mathtools}
\usepackage{amsthm}
\usepackage{bm}
\usepackage{graphicx}
\usepackage{booktabs}
\usepackage{tabularx}
\usepackage{array}
\usepackage{enumitem}
\usepackage{placeins}
\usepackage{microtype}
\usepackage{xcolor}
\usepackage{geometry}
\usepackage{hyperref}
\usepackage[nameinlink,noabbrev]{cleveref}

\graphicspath{{./}}
\hypersetup{
  colorlinks=true,
  linkcolor=blue!45!black,
  citecolor=blue!45!black,
  urlcolor=blue!45!black,
  pdftitle={Boundary Laws and Phase Transitions for an All-Sibling-Pair Ising Model on Rooted Cayley Trees}
}

\newtheorem{theorem}{Theorem}[section]
\newtheorem{proposition}[theorem]{Proposition}

\newtheorem{corollary}[theorem]{Corollary}
\theoremstyle{definition}
\newtheorem{definition}[theorem]{Definition}
\newtheorem{example}[theorem]{Example}
\newtheorem{remark}[theorem]{Remark}

\newcommand{\R}{\mathbb{R}}
\newcommand{\E}{\mathbb{E}}
\newcommand{\Var}{\operatorname{Var}}
\newcommand{\Cov}{\operatorname{Cov}}

\newcommand{\Ccrit}{\mathcal{C}}
\newcommand{\CBLGM}{\mathrm{CBLGM}}
\newcommand{\PBLGM}{\mathrm{P2BLGM}}
\newcommand{\dd}{\,\mathrm{d}}
\newcommand{\doi}[1]{\href{https://doi.org/#1}{doi:#1}}

\title[Boundary Laws for an All-Sibling-Pair Ising Model]{\textbf{Boundary Laws and Phase Transitions for an All-Sibling-Pair Ising Model\\
on Rooted Cayley Trees: Exact Low-Order Coexistence, Periodic States, and Field Folds}}

\author[F. Mukhamedov]{Farrukh Mukhamedov}
\address{Department of Mathematical Sciences, College of Science, United Arab Emirates University, P.O. Box 15551, Al Ain, Abu Dhabi, United Arab Emirates}
\email{farrukh.m@uaeu.ac.ae}

\author[C. H. Pah]{Chin Hee Pah}
\address{Department of Computational and Theoretical Sciences, Kulliyyah of Science, International Islamic University Malaysia, IIUM Kuantan Campus, Pahang, Malaysia}
\email{pahchinhee@iium.edu.my *Corresponding Author Email}


\begin{document}
\begin{abstract}
We study a binary-spin Ising model on a rooted Cayley tree of arbitrary forward branching order $k \ge 2$, incorporating parent--child, all-sibling-pair, and parent--sibling--sibling ternary interactions. Applying Kolmogorov consistency, we derive an exact closed-form binomial boundary-law recurrence and construct both constant and generation-period-two splitting Gibbs measures. In the symmetric zero-field model, we establish a unique local critical curve $a_c(b) > 1$ with a complete homogeneous stability strip, proving a parity-dependent strong-frustration scaling law $a_c(b) \sim \gamma_k/b$ as $b \downarrow 0$. We prove the existence of at least three constant fixed points for $a > a_c(b)$, and at least one prime period-two orbit---generating two parity-shifted periodic Gibbs measures---for $a < a_c(b)^{-1}$. For $k=2$ and $k=3$ cases, we deliver the exact global classifications with closed-form roots. Using an odd-cumulant normal form, we prove that critical exponents are $1/2$, $1$, and $3$. Finally, we derive exact nonzero-field fold equations and local-star observables.
\end{abstract}

\maketitle

\section{Introduction}

Boundary-law recursions are a classical tool for constructing Gibbs measures on trees; foundational references could be found in Preston, Spitzer, Zachary, Georgii, and Rozikov~\cite{preston1974,spitzer1975,zachary1983,georgii1988,rozikov2013}.  Due to  a Cayley tree is non-amenable, the boundary of a ball remains comparable with its volume, and distinct boundary laws can generate distinct infinite-volume states~\cite{lyons1989,lyons2000,bleher1990,bleher2001}.

An order-two Ising model with nearest-neighbor, sibling, and restricted ternary interactions was studied in ~\cite{ganikhodjaev2004}.  Related arbitrary-order models have also been considered, including competing binary and $k$-tuple interactions~\cite{ganikhodjaev2011}, selected higher-order sibling models~\cite{ali2013}, and also a  recent inhomogeneous models on $(m,k)$-ary trees~\cite{qawasmeh2026}.  The contribution here is  a closed binomial boundary-law formula and analysis for the particular extension in which every pair of children of a common parent interacts and every such pair participates in a ternary interaction with its parent.

The main results are as follows.
\begin{enumerate}[label=\textup{(\roman*)},leftmargin=2.2em]
\item We derive the arbitrary-$k$ boundary-law recurrence with a consistent separation between the physical field and the boundary message, and we give block-Markov DLR constructions for constant and generation-period-two boundary laws.
\item In the symmetric model $J_3=h=0$, we prove reciprocal symmetry, the exact derivative sign, a unique local critical curve $a_c(b)$, and the complete homogeneous scalar-stability strip $a_c(b)^{-1}<a<a_c(b)$.
\item We determine the endpoint behavior of the critical curve: $a_c(b)$ has a finite strong-ferromagnetic-sibling limit as $b\to\infty$ and satisfies a parity-dependent law $a_c(b)\sim\gamma_k/b$ as $b\downarrow0$.
\item We prove complementary phase-existence results: at least three positive constant boundary-law fixed points for $a>a_c(b)$, and at least one prime period-two orbit, generating two parity-shifted periodic Gibbs measures, for $a<a_c(b)^{-1}$.
\item For $k=2$ and $k=3$, we give exact necessary-and-sufficient classifications of both positive fixed points and prime period-two orbits, including closed roots, exact root magnetizations, and exact low-order phase tables.
\item We derive odd-cumulant normal forms at both critical branches.  The upper branch has homogeneous boundary-law exponents $1/2$, $1$, and $3$ at every nondegenerate supercritical pitchfork; at the reflected nondegenerate lower branch there is a flip bifurcation whose staggered period-two order parameter has exponent $1/2$.  The multiplier expansions show that the born fixed points, and respectively the born reciprocal two-cycle, are locally attracting in the supercritical case.  The unfrustrated critical points are supercritical for every $k$, and the full $k=2,3$ critical curves are supercritical.
\item We translate the coupling-space results into fixed-coupling temperature paths.  For $J_1\ne0$ and $J\ge0$ there exist a unique crossing of the local critical curve for every $k$; for $k=2,3$ we obtain an exact criterion showing that antiferromagnetic sibling coupling suppresses the transition when $|J|\ge|J_1|$.
\item For $J_3\ne0$, we state the correct combined spin-flip/$J_3$-reversal symmetry, identify rigorous increasing and decreasing regions of the recurrence, and calculate the first-order displacement caused by a weak ternary coupling.
\item For nonzero field, we derive exact fold and degenerate-fold conditions, a homogeneous root-response formula, and an explicit $k=2$ scalar bistability interval.
\end{enumerate}

The scope is deliberately precise.  A positive constant boundary law generates a constant boundary-law Gibbs measure in the splitting/block-Markov class defined below.  We do not claim that all translation-invariant DLR Gibbs measures are of this form, and homogeneous scalar-recursion stability is not identified with extremality or non-reconstruction.

\section{Geometry and Hamiltonian}\label{sec:model}

Let $\Gamma_k=(V,L)$ be a rooted semi-infinite Cayley tree with forward branching number $k\ge2$.  Its root is $x_0$.  Every vertex has exactly $k$ successors; every non-root vertex also has one parent.  Define
\[
 S_n=\{x\in V:d(x,x_0)=n\},
 \qquad
 V_n=\bigcup_{m=0}^n S_m,
\]
and let $S(x)$ be the set of $k$ children of $x$.

A spin configuration is a map $\sigma:V\to\{-1,+1\}$.  For a finite ball $V_n$, with all interaction terms restricted to vertices contained in $V_n$, set
\begin{align}
H_n(\sigma)
={}&-J_1\sum_{\langle x,y\rangle\subset V_n}\sigma(x)\sigma(y)
   -J\sum_{x\in V_{n-1}}\ \sum_{\{y,z\}\subset S(x)}\sigma(y)\sigma(z)
\notag\\
&-J_3\sum_{x\in V_{n-1}}\ \sum_{\{y,z\}\subset S(x)}
          \sigma(x)\sigma(y)\sigma(z)
   -h\sum_{x\in V_n}\sigma(x).
\label{eq:Hamiltonian}
\end{align}
Here $J_1$ is the parent--child coupling, $J$ couples every unordered pair of siblings, $J_3$ is the corresponding parent--sibling-pair ternary coupling, and $h$ is a uniform external field.  Equation~\eqref{eq:Hamiltonian} is a model definition; it is not claimed to be the unique higher-order extension of the order-two interaction.

Throughout, $\beta>0$.  We use the positive parameters
\begin{equation}
 a=e^{\beta J_1},\qquad
 b=e^{\beta J},\qquad
 \eta=e^{\beta J_3},\qquad
 \lambda=e^{2\beta h}.
\label{eq:parameters}
\end{equation}

\section{Boundary laws, consistency, and the block Gibbs measure}\label{sec:boundary}

For each $n\ge1$ and boundary fields $h_{s,x}\in\R$, $s\in\{-1,+1\}$, define
\begin{equation}
 \mu^{(n)}(\sigma_{V_n})
 =\frac{1}{Z_n}
  \exp\left[-\beta H_n(\sigma_{V_n})
  +\sum_{x\in S_n}h_{\sigma(x),x}\right].
\label{eq:finite-measure}
\end{equation}
For each vertex define the boundary-only ratio
\begin{equation}
 r_x=e^{h_{+1,x}-h_{-1,x}}
\label{eq:r-def}
\end{equation}
and the total effective-field ratio
\begin{equation}
 z_x=e^{2\beta h}r_x=\lambda r_x.
\label{eq:z-def}
\end{equation}
The physical field acting on a child combines with its boundary message, so a positive child contributes $z_y$ relative to a negative child.

\begin{theorem}[Boundary-law consistency]\label{thm:consistency}
The family $(\mu^{(n)})_{n\ge1}$ in \cref{eq:finite-measure} is projectively consistent under the restrictions $V_n\to V_m$, $1\le m<n$, if and only if, for every non-root vertex $x$,
\begin{equation}
 z_x=\lambda\,
 \frac{
 \displaystyle\sum_{\tau\in\{-1,+1\}^{S(x)}}
 e^{\beta J_1\sum_y\tau_y+(\beta J+\beta J_3)\sum_{y<z}\tau_y\tau_z}
 \prod_{y\in S(x)}z_y^{(1+\tau_y)/2}}
 {
 \displaystyle\sum_{\tau\in\{-1,+1\}^{S(x)}}
 e^{-\beta J_1\sum_y\tau_y+(\beta J-\beta J_3)\sum_{y<z}\tau_y\tau_z}
 \prod_{y\in S(x)}z_y^{(1+\tau_y)/2}}.
\label{eq:multivariate-recurrence}
\end{equation}
Its common one-site root marginal may be denoted by $\mu^{(0)}$; adjoining this marginal gives a consistent family indexed by $n\ge0$.  Every consistent family has a unique projective-limit probability measure.  This statement does not assert uniqueness over different boundary laws.
\end{theorem}

\begin{proof}
When the spins in $S_n$ are summed out, terms associated with different parents in $S_{n-1}$ factor.  For one child $y$, factor $e^{-\beta h+h_{-1,y}}$ from $e^{\beta h\tau_y+h_{\tau_y,y}}$.  The residual factor is $1$ for $\tau_y=-1$ and
\[
 e^{2\beta h+h_{+1,y}-h_{-1,y}}=z_y
\]
for $\tau_y=+1$.  Taking the ratio of the local sums for parent spins $+1$ and $-1$ gives $r_x$; multiplication by $\lambda$ gives \cref{eq:multivariate-recurrence}.  Reversing the calculation proves sufficiency.  The recursion is imposed only at non-root vertices because the consistency checks start with $V_n\to V_{n-1}$ for $n\ge2$; the root distribution is the induced marginal and is not an independent boundary datum.
\end{proof}

\subsection{Constant boundary laws and the block transition kernel}

For $s\in\{-1,+1\}$ and a child block $\tau=(\tau_1,\ldots,\tau_k)$, write
\[
 M(\tau)=\sum_{i=1}^k\tau_i,
 \qquad
 W(\tau)=\sum_{1\le i<j\le k}\tau_i\tau_j,
 \qquad
 t(\tau)=\#\{i:\tau_i=+1\}.
\]
For a positive number $z$, define
\begin{align}
 N_s(z)
 &=\sum_{\tau\in\{-1,+1\}^k}
 a^{sM(\tau)}b^{W(\tau)}\eta^{sW(\tau)}z^{t(\tau)},
\label{eq:Ns}\\
 K_z(\tau\mid s)
 &=\frac{a^{sM(\tau)}b^{W(\tau)}\eta^{sW(\tau)}z^{t(\tau)}}{N_s(z)}.
\label{eq:block-kernel}
\end{align}
Thus $K_z(\cdot\mid s)$ is a probability distribution on the entire sibling block, not a product of one-child kernels.

\begin{proposition}[Block-Markov Gibbs construction]\label{prop:block-construction}
Suppose that $z>0$ satisfies
\begin{equation}
 z=\lambda\frac{N_{+1}(z)}{N_{-1}(z)}.
\label{eq:constant-fixed}
\end{equation}
Define the root law
\begin{equation}
 \pi_z(s)=
 \frac{\lambda^{s/2}N_s(z)}
 {\lambda^{1/2}N_{+1}(z)+\lambda^{-1/2}N_{-1}(z)}.
\label{eq:root-law}
\end{equation}
Then
\begin{equation}
 \nu_z(\sigma_{V_n})
 =\pi_z(\sigma(x_0))
  \prod_{x\in V_{n-1}}K_z(\sigma_{S(x)}\mid\sigma(x))
\label{eq:block-cylinders}
\end{equation}
defines a consistent family and hence an infinite-volume Gibbs measure for the specification induced by \cref{eq:Hamiltonian}.  It is invariant under automorphisms preserving the rooted orientation and uses the same boundary law at every star.  Moreover,
\begin{equation}
 \frac{\pi_z(+1)}{\pi_z(-1)}=z,
\label{eq:root-odds}
\end{equation}
so distinct positive fixed points produce distinct measures.
\end{proposition}

\begin{proof}
Equation~\eqref{eq:block-cylinders} is projectively consistent because it is generated recursively by a root law and normalized block kernels.  To identify the Gibbs specification, expand the product.  The numerator of each kernel supplies exactly the parent--child, sibling, and ternary Boltzmann factors of one star.  If a non-root internal spin $s$ appears once as a child and once as a parent, its message and normalization combine according to
\[
 \frac{z^{(1+s)/2}}{N_s(z)}
 =\frac{\lambda^{(1+s)/2}}{N_{-1}(z)},
\]
where \cref{eq:constant-fixed} was used.  Up to a spin-independent constant, this is $e^{\beta hs}$.  At the root, the factor $N_s(z)$ in \cref{eq:root-law} cancels the first kernel normalization and leaves the same physical field.  Boundary vertices retain precisely the boundary-law factor.  Therefore the finite cylinder densities agree with \cref{eq:finite-measure}, and the projective limit satisfies the associated DLR equations.  Finally, \cref{eq:root-odds} follows immediately from \cref{eq:constant-fixed,eq:root-law}.
\end{proof}

\begin{definition}
A measure obtained from a positive constant solution of \cref{eq:constant-fixed} will be called a \emph{constant boundary-law Gibbs measure} (\(\CBLGM\)).  This is the block-splitting class studied in the remainder of the paper.
\end{definition}

\begin{definition}[Boundary-law phase transition]\label{def:boundary-law-transition}
Within the boundary-law classes studied here, a \emph{constant-boundary-law coexistence transition} is a parameter value at which the number of positive constant solutions of \cref{eq:constant-fixed} changes.  A \emph{generation-period-two transition} is a parameter value at which a prime positive two-cycle of the boundary-law map $f_{k,\eta,\lambda}$ is created or destroyed.  These terms describe multiplicity and bifurcation within the constant or generation-period-two boundary-law classes; they do not assert a complete classification of all DLR Gibbs measures or extremal states.
\end{definition}

\section{\texorpdfstring{The arbitrary-$k$ recurrence}{The arbitrary-k recurrence}}\label{sec:recurrence}

Assume a constant message on each generation.  If exactly $t$ of the $k$ children are positive, define
\begin{equation}
 M_t=2t-k,
 \qquad
 W_t=W(t,k)=\frac{M_t^2-k}{2}.
\label{eq:M-W}
\end{equation}
The identity
\[
 \sum_{1\le i<j\le k}\tau_i\tau_j
 =\frac12\left[\left(\sum_{i=1}^k\tau_i\right)^2-k\right]
\]
shows that $W_t$ is the sibling-pair spin sum.  There are $\binom{k}{t}$ configurations with this value of $t$.

Define
\begin{align}
 P_{k,\eta}(z)
 &=\sum_{t=0}^k\binom{k}{t}a^{M_t}(b\eta)^{W_t}z^t,
\label{eq:P-def}\\
 Q_{k,\eta}(z)
 &=\sum_{t=0}^k\binom{k}{t}a^{-M_t}(b/\eta)^{W_t}z^t.
\label{eq:Q-def}
\end{align}
Then $N_{+1}=P_{k,\eta}$ and $N_{-1}=Q_{k,\eta}$.  If $z_j$ denotes the common effective-field ratio assigned to generation $S_j$, the boundary-law relation points from the children toward the root:
\begin{equation}
 z_j=f_{k,\eta,\lambda}(z_{j+1}),\qquad j\ge1,
 \qquad
 f_{k,\eta,\lambda}(z)=\lambda\frac{P_{k,\eta}(z)}{Q_{k,\eta}(z)}.
\label{eq:master-map}
\end{equation}
For dynamical analysis one may equivalently introduce an inward-iteration index $m$ and write $u_{m+1}=f_{k,\eta,\lambda}(u_m)$.  Fixed points and prime cycles of the map are independent of this auxiliary indexing convention.  All coefficients are positive, so the map is smooth on $(0,\infty)$.

\subsection{The order-two specialization}

For $k=2$, $W_0=W_2=1$ and $W_1=-1$.  Cancelling the common factors gives
\begin{equation}
 f_{2,\eta,\lambda}(z)
 =\lambda
 \frac{b^2\eta^2+2a^2z+a^4b^2\eta^2z^2}
 {a^4b^2+2a^2\eta^2z+b^2z^2}.
\label{eq:k2-map}
\end{equation}
This is the quadratic rational map associated with the order-two interaction in the total effective-field variable $z$.  Comparison with previously published formulas requires consistent parameter conventions and boundary-variable definitions.

\section{The symmetric zero-field model}\label{sec:symmetric}

Throughout this section,
\begin{equation}
 J_3=0,\qquad h=0,
 \qquad\text{equivalently}\qquad \eta=\lambda=1.
\label{eq:symmetric-assumptions}
\end{equation}
Write $P_k=P_{k,1}$, $Q_k=Q_{k,1}$, and $f_k=P_k/Q_k$.

\subsection{Reciprocal symmetry and derivative sign}

\begin{proposition}[Reciprocal symmetry]\label{prop:reciprocal}
Under \cref{eq:symmetric-assumptions},
\begin{equation}
 Q_k(z)=z^kP_k(z^{-1}),
 \qquad
 f_k(z^{-1})=f_k(z)^{-1}.
\label{eq:reciprocal}
\end{equation}
In particular, $f_k(1)=1$.
\end{proposition}

\begin{proof}
Substitute $j=k-t$ in $z^kP_k(z^{-1})$ and use $M_{k-j}=-M_j$, $W_{k-j}=W_j$, and $\binom{k}{k-j}=\binom{k}{j}$.
\end{proof}

\begin{proposition}[Sign of the derivative]\label{prop:monotonicity}
For every $b>0$ and $z>0$:
\begin{enumerate}[label=\textup{(\roman*)}]
\item if $a>1$, then $f_k'(z)>0$;
\item if $a=1$, then $f_k(z)\equiv1$;
\item if $0<a<1$, then $f_k'(z)<0$.
\end{enumerate}
\end{proposition}

\begin{proof}
Write $P_k(z)=\sum_t p_tz^t$ and $Q_k(z)=\sum_tq_tz^t$, where
\[
 p_t=\binom{k}{t}a^{M_t}b^{W_t},
 \qquad
 q_t=\binom{k}{t}a^{-M_t}b^{W_t}.
\]
Pairing the terms indexed by $(s,t)$ and $(t,s)$ gives
\begin{equation}
 P_k'(z)Q_k(z)-P_k(z)Q_k'(z)
 =\sum_{0\le t<s\le k}(s-t)(p_sq_t-p_tq_s)z^{s+t-1}.
\label{eq:derivative-pairing}
\end{equation}
For $s>t$,
\[
 p_sq_t-p_tq_s
 =\binom{k}{s}\binom{k}{t}b^{W_s+W_t}
  \left(a^{2(s-t)}-a^{-2(s-t)}\right).
\]
Its sign is the sign of $a-1$.
\end{proof}

\subsection{Local stability equations}

Set
\begin{equation}
 \omega_t=\binom{k}{t}a^{M_t}b^{W_t},
 \qquad
 S_k=\sum_{t=0}^k\omega_t.
\label{eq:omega}
\end{equation}
Using $t\mapsto k-t$ in $Q_k'(1)$ gives
\begin{equation}
 f_k'(1)=\frac{\sum_{t=0}^kM_t\omega_t}{\sum_{t=0}^k\omega_t}.
\label{eq:fprime-expectation}
\end{equation}
The homogeneous scalar fixed point is locally stable when $|f_k'(1)|<1$ and unstable when $|f_k'(1)|>1$.

Define the critical Laurent polynomials
\begin{equation}
 \Ccrit_k^{(\pm)}(a,b)
 =\sum_{t=0}^k(M_t\mp1)\binom{k}{t}a^{2t}b^{W_t}.
\label{eq:critical-laurent}
\end{equation}
Then
\begin{equation}
 f_k'(1)=+1\iff \Ccrit_k^{(+)}(a,b)=0,
 \qquad
 f_k'(1)=-1\iff \Ccrit_k^{(-)}(a,b)=0.
\label{eq:critical-equivalence}
\end{equation}
Because some $W_t$ are negative, \cref{eq:critical-laurent} is a Laurent polynomial in $b$.  The ordinary polynomial
\begin{equation}
 \widetilde{\Ccrit}_k^{(\pm)}(a,b)
 =b^{\lfloor k/2\rfloor}\Ccrit_k^{(\pm)}(a,b)
\label{eq:critical-polynomial}
\end{equation}
has the same positive zero set.

\subsection{The critical curve and complete scalar-stability strip}

For $\alpha=\log a$, define the probability distribution
\begin{equation}
 \pi_{\alpha,b}(t)
 =\frac{1}{Z(\alpha,b)}
  \binom{k}{t}e^{\alpha M_t}b^{W_t},
 \qquad t=0,\ldots,k.
\label{eq:tilted-distribution}
\end{equation}
Equation~\eqref{eq:fprime-expectation} says that $f_k'(1)=\E[M]$ under this law.

\begin{theorem}[Existence, uniqueness, and monotonicity of the local critical curve]\label{thm:critical-monotone}
For every $k\ge2$ and $b>0$, there is a unique $a_c(b)>1$ satisfying
\[
 f_k'(1;a_c(b),b)=1.
\]
The function $a_c:(0,\infty)\to(1,\infty)$ is smooth and strictly decreasing.  On the critical curve,
\begin{equation}
 \frac{\dd\log a_c}{\dd\log b}
 =-\frac{\tfrac12\Cov(M,M^2)}{\Var(M)}<0,
\label{eq:log-slope}
\end{equation}
where the moments are taken under \cref{eq:tilted-distribution} at $a=a_c(b)$.
\end{theorem}

\begin{proof}
At $a=1$, symmetry gives $\E[M]=0$.  As $\alpha\to\infty$, the distribution concentrates on $M=k$, so $\E[M]\to k>1$.  Moreover,
\[
 \frac{\partial}{\partial\alpha}\E[M]=\Var(M)>0,
\]
which proves existence and uniqueness.

Differentiation with respect to $\log b$ gives
\[
 \frac{\partial}{\partial\log b}\E[M]
 =\Cov(M,W)
 =\frac12\Cov(M,M^2).
\]
Let $R=|M|$.  Conditional on $R=r$ under the exponentially tilted symmetric distribution,
\[
 \E[M\mid R=r]=r\tanh(\alpha r),
 \qquad
 M^2=r^2.
\]
Both $r\mapsto r\tanh(\alpha r)$ and $r\mapsto r^2$ are strictly increasing for $\alpha>0$.  Since the support contains at least two values of $R$, their covariance is strictly positive.  The implicit-function theorem yields \cref{eq:log-slope}.
\end{proof}

\begin{corollary}[Complete homogeneous scalar-stability strip]\label{cor:stability-strip}
Let $a_+(b)=a_c(b)$ and $a_-(b)=a_c(b)^{-1}$.  Then
\begin{align*}
 0<a<a_-(b)&\quad\Longrightarrow\quad f_k'(1)<-1,\\
 a_-(b)<a<a_+(b)&\quad\Longleftrightarrow\quad |f_k'(1)|<1,\\
 a>a_+(b)&\quad\Longrightarrow\quad f_k'(1)>1.
\end{align*}
At $a=a_\pm(b)$, the derivative equals $\pm1$.
\end{corollary}

\begin{proof}
Replacing $a$ by $a^{-1}$ reflects the distribution in \cref{eq:tilted-distribution} under $M\mapsto-M$, so
\[
 f_k'(1;a^{-1},b)=-f_k'(1;a,b).
\]
The function is strictly increasing in $\log a$ because its derivative is $\Var(M)>0$.
\end{proof}

\begin{corollary}[Unfrustrated threshold and logarithmic sensitivity]\label{cor:unfrustrated}
At $b=1$,
\begin{equation}
 a_c(1)=\sqrt{\frac{k+1}{k-1}},
\label{eq:bethe-threshold}
\end{equation}
and
\begin{equation}
 \left.\frac{\dd\log a_c}{\dd\log b}\right|_{b=1}
 =-\frac{k-1}{k}.
\label{eq:unfrustrated-slope}
\end{equation}
\end{corollary}

\begin{proof}
At $b=1$, $M$ is the sum of $k$ independent $\{\pm1\}$ variables with single-spin mean $(a^2-1)/(a^2+1)$.  Hence
\[
 f_k'(1)=k\frac{a^2-1}{a^2+1},
\]
which gives \cref{eq:bethe-threshold}.  At criticality, $\E[M]=1$,
\[
 \Var(M)=\frac{k^2-1}{k},
 \qquad
 \Cov(M,M^2)=\frac{2(k^2-1)(k-1)}{k^2}.
\]
Substitution into \cref{eq:log-slope} gives \cref{eq:unfrustrated-slope}.
\end{proof}

\begin{theorem}[Endpoint limits of the local critical curve]\label{thm:critical-endpoints}
For every $k\ge2$,
\begin{equation}
 \lim_{b\to\infty}a_c(b)
 =\delta_k:=\left(\frac{k+1}{k-1}\right)^{1/(2k)}.
\label{eq:ac-large-b}
\end{equation}
Moreover,
\begin{equation}
 \lim_{b\downarrow0}b\,a_c(b)=\gamma_k,
\label{eq:ac-small-b}
\end{equation}
where
\begin{equation}
 \gamma_k=
 \begin{cases}
 \displaystyle\sqrt{\frac{k+2}{k}}, & k\text{ even},\\[2mm]
 \displaystyle\left(\frac{k+3}{k-1}\right)^{1/4}, & k\text{ odd}.
 \end{cases}
\label{eq:gamma-k}
\end{equation}
Thus strong ferromagnetic sibling coupling lowers the local nearest-neighbor threshold to the finite value $\delta_k$, whereas strong antiferromagnetic sibling frustration raises it asymptotically like $\gamma_k/b$.
\end{theorem}

\begin{proof}
The critical equation may be written as
\begin{equation}
 \sum_{t=0}^k(M_t-1)\binom{k}{t}a^{M_t}b^{W_t}=0.
\label{eq:critical-numerator-M}
\end{equation}
Because $a_c(b)$ is decreasing and bounded below by $1$, it has a finite limit as $b\to\infty$.  The maximal value of $W_t$ is $k(k-1)/2$, attained only at $M=\pm k$.  Dividing \cref{eq:critical-numerator-M} by $b^{k(k-1)/2}$ and taking the limit gives
\[
 (k-1)a^k-(k+1)a^{-k}=0,
\]
which yields \cref{eq:ac-large-b}.

For $b\downarrow0$, write $a=c/b$.  Then
\[
 a^M b^W=c^M b^{E(M)},
 \qquad
 E(M):=W-M=\frac{(M-1)^2-(k+1)}{2}.
\]
If $k=2m$ is even, the two minimizers of $E(M)$ are $M=0$ and $M=2$.  After division by the common smallest power of $b$, the limiting critical numerator is
\[
 -\binom{k}{m}+\binom{k}{m+1}c^2.
\]
Its unique positive zero is
\[
 c^2=\frac{\binom{k}{m}}{\binom{k}{m+1}}
 =\frac{m+1}{m}=\frac{k+2}{k}.
\]

If $k=2m+1$ is odd, the unique minimizer is $M=1$, whose coefficient $M-1$ vanishes.  The first nonzero contributions come from $M=-1$ and $M=3$, at the same next order in $b$.  After division by that power, the limiting numerator is
\[
 -2\binom{k}{m}c^{-1}
 +2\binom{k}{m+2}c^3.
\]
Its unique positive zero satisfies
\[
 c^4=\frac{\binom{k}{m}}{\binom{k}{m+2}}
 =\frac{m+2}{m}=\frac{k+3}{k-1}.
\]
In both parity cases, the critical numerator is strictly increasing in $\log a$ because its normalized form is $\E[M]-1$ and $\partial_{\log a}\E[M]=\Var(M)>0$.  Therefore the limiting sign changes just obtained squeeze $b\,a_c(b)$ to the stated unique constants.
\end{proof}

\subsection{Fixed-point coexistence and period-two states}

\begin{theorem}[At least three positive fixed points]\label{thm:three-sufficient}
If $a>a_c(b)$, then $f_k(z)=z$ has at least three distinct positive solutions $z_-,1,z_+$ satisfying
\[
 0<z_-<1<z_+,
 \qquad z_-z_+=1.
\]
Each solution generates a distinct $\CBLGM$.
\end{theorem}

\begin{proof}
Define
\[
 g(x)=\log f_k(e^x),
 \qquad D(x)=g(x)-x.
\]
By reciprocal symmetry, $g$ and $D$ are odd.  Since $a>a_c(b)$, $D'(0)=f_k'(1)-1>0$, so $D(x)>0$ for all sufficiently small $x>0$.  The rational map is bounded and
\[
 \lim_{z\to\infty}f_k(z)=a^{2k},
\]
so $D(x)\to-\infty$ as $x\to\infty$.  The intermediate value theorem gives a positive nonzero root; oddness gives its negative.  Distinctness of the corresponding measures follows from \cref{eq:root-odds}.
\end{proof}

\begin{remark}
This theorem is intentionally one-way.  For arbitrary $k$, a converse would require a global root-count or single-crossing theorem excluding nontrivial fixed points born away from $z=1$.
\end{remark}

\begin{proposition}[Minimal and maximal fixed points]\label{prop:minmax}
If $a>1$, the interval $I=[a^{-2k},a^{2k}]$ is invariant under $f_k$.  The endpoint iterations satisfy
\[
 f_k^{\circ n}(a^{-2k})\nearrow z_{\min},
 \qquad
 f_k^{\circ n}(a^{2k})\searrow z_{\max},
\]
where $z_{\min}$ and $z_{\max}$ are the minimal and maximal positive fixed points.  They obey $z_{\min}z_{\max}=1$.
\end{proposition}

\begin{proof}
The map is increasing and has endpoint limits $a^{-2k}$ and $a^{2k}$.  Hence it maps $I$ into itself and the endpoint iterations are monotone and bounded.  Their limits are fixed points.  Minimality, maximality, and reciprocity follow from monotonicity and \cref{prop:reciprocal}.
\end{proof}

\begin{theorem}[Existence of a prime period-two orbit]\label{thm:period-two}
If $0<a<a_c(b)^{-1}$, then $f_k$ has at least one prime period-two orbit in $(0,\infty)$.
\end{theorem}

\begin{proof}
By \cref{prop:monotonicity}, $f_k$ is strictly decreasing, so $z=1$ is its unique fixed point.  In logarithmic coordinates $g(x)=\log f_k(e^x)$ is odd, strictly decreasing, and bounded.  Let $G=g\circ g$.  Then $G$ is odd and increasing, and
\[
 G'(0)=g'(0)^2=f_k'(1)^2>1.
\]
Thus $G(x)-x>0$ for all sufficiently small $x>0$.  Since $G$ is bounded, $G(x)-x\to-\infty$ as $x\to\infty$.  Hence $G(x)=x$ has a positive nonzero solution.  It cannot be a fixed point of $g$, because $0$ is the unique fixed point.  Transforming back with $z=e^x$ gives a prime two-cycle.
\end{proof}

\begin{corollary}[Generation-period-two boundary-law Gibbs measures]\label{cor:period-two-measures}
Let $(z_0,z_1)$ be a prime two-cycle of the symmetric map, so $z_0=f_k(z_1)$ and $z_1=f_k(z_0)$.  Assign $z_{2j}=z_0$ and $z_{2j+1}=z_1$.  At a parent in generation $j$, use the block kernel $K_{z_{j+1}}$ from \cref{eq:block-kernel}, and use the root law
\[
 \pi^{(0)}(s)=\frac{N_s(z_1)}{N_{+1}(z_1)+N_{-1}(z_1)}.
\]
This defines a generation-period-two boundary-law Gibbs measure whose root odds are $z_0$.  Swapping $z_0$ and $z_1$ gives a second, distinct measure whose root odds are $z_1$.  Thus every prime two-cycle generates two parity-shifted \emph{period-two boundary-law Gibbs measures} (\(\PBLGM\)s).
\end{corollary}

\begin{proof}
For an internal spin $s$ in generation $j$, the factor inherited from its parent and the normalization of its own child block combine as
\[
 \frac{z_j^{(1+s)/2}}{N_s(z_{j+1})}
 =\frac{1}{N_{-1}(z_{j+1})},\quad s=-1,
 \qquad
 \frac{z_j}{N_{+1}(z_{j+1})}
 =\frac{1}{N_{-1}(z_{j+1})},\quad s=+1,
\]
where $z_j=N_{+1}(z_{j+1})/N_{-1}(z_{j+1})$ and $h=0$ were used.  Hence the same telescoping calculation as in \cref{prop:block-construction} gives the DLR specification.  The root-law odds equal $N_{+1}(z_1)/N_{-1}(z_1)=z_0$.  The swapped construction has root odds $z_1\ne z_0$, so the two measures are distinct.
\end{proof}

\begin{remark}
The theorem proves existence, not uniqueness or attraction, of a period-two orbit.  A global classification requires analysis of the positive roots of $f_k^{\circ2}(z)-z$ after removal of the fixed-point factor.
\end{remark}

\subsection{Odd-cumulant normal form}

Let $\kappa_j(\alpha,b)$ be the $j$th cumulant of $M$ under \cref{eq:tilted-distribution}, and let
\[
 K_{\alpha,b}(s)=\log\E[e^{sM}]
\]
be its cumulant-generating function.

\begin{proposition}[Exact cumulant representation]\label{prop:cumulant-representation}
For $g(x)=\log f_k(e^x)$,
\begin{equation}
 g(x)=K_{\alpha,b}(x/2)-K_{\alpha,b}(-x/2).
\label{eq:cumulant-representation}
\end{equation}
Consequently,
\begin{equation}
 g(x)-x
 =(\kappa_1-1)x+\frac{\kappa_3}{24}x^3
 +\frac{\kappa_5}{1920}x^5+O(x^7).
\label{eq:normal-expansion}
\end{equation}
\end{proposition}

\begin{proof}
Because $t=(M_t+k)/2$,
\[
 P_k(e^x)=e^{kx/2}\sum_t\omega_t e^{M_tx/2},
 \qquad
 Q_k(e^x)=e^{kx/2}\sum_t\omega_t e^{-M_tx/2}.
\]
Taking the logarithm of their ratio gives \cref{eq:cumulant-representation}; Taylor expansion gives \cref{eq:normal-expansion}.
\end{proof}

\begin{theorem}[Local pitchfork normal form and multiplier]\label{thm:normal-form}
Fix $b>0$, write
\[
 f_{\alpha,b}(z):=f_k(z)\big|_{a=e^\alpha},
 \qquad
 g_{\alpha,b}(x):=\log f_{\alpha,b}(e^x),
\]
and put $\alpha_c=\log a_c(b)$.  Let $\kappa_3^c=\kappa_3(\alpha_c,b)$.  If $\kappa_3^c\ne0$, the nonzero small solutions of $g_{\alpha,b}(x)=x$ satisfy
\begin{equation}
 x_\pm^2
 =-\frac{24\Var_c(M)}{\kappa_3^c}(\alpha-\alpha_c)
  +o(|\alpha-\alpha_c|),
\label{eq:x-scaling}
\end{equation}
where $\Var_c$ is evaluated at $(\alpha_c,b)$.  The corresponding root magnetizations obey
\begin{equation}
 m_{\mathrm{root},\pm}^2
 =-\frac{6\Var_c(M)}{\kappa_3^c}(\alpha-\alpha_c)
  +o(|\alpha-\alpha_c|).
\label{eq:m-scaling}
\end{equation}
Along either nonzero branch, the scalar multiplier has the expansion
\begin{equation}
 f_{\alpha,b}'(e^{x_\pm})
 =1-2\Var_c(M)(\alpha-\alpha_c)
  +o(|\alpha-\alpha_c|).
\label{eq:pitchfork-multiplier}
\end{equation}
Consequently, if $\kappa_3^c<0$, the nonzero fixed points exist for $\alpha>\alpha_c$ and are locally attracting for $\alpha$ sufficiently close to $\alpha_c$; this is a supercritical pitchfork.  If $\kappa_3^c>0$, the local nonzero branch exists for $\alpha<\alpha_c$ and is repelling; this is a subcritical pitchfork.
\end{theorem}

\begin{proof}
The odd analytic function
\[
 D(x,\alpha)=g_{\alpha,b}(x)-x
\]
can be written as $D(x,\alpha)=x\Phi(x^2,\alpha)$, where
\[
 \Phi(0,\alpha)=\kappa_1(\alpha,b)-1,
 \qquad
 \partial_y\Phi(0,\alpha_c)=\frac{\kappa_3^c}{24}.
\]
The implicit-function theorem yields an analytic branch $y=x^2$ through $(0,\alpha_c)$.  Since
\[
 \partial_\alpha\kappa_1=\Var(M),
\]
its first-order expansion is \cref{eq:x-scaling}.  The identity
$m_{\mathrm{root}}=\tanh(x/2)=x/2+O(x^3)$ gives \cref{eq:m-scaling}.

Differentiating the cumulant expansion gives, locally uniformly in $\alpha$,
\[
 \partial_x g_{\alpha,b}(x)
 =\kappa_1(\alpha,b)+\frac{\kappa_3(\alpha,b)}8x^2+O(x^4).
\]
Also
\[
 \kappa_1(\alpha,b)
 =1+\Var_c(M)(\alpha-\alpha_c)+o(|\alpha-\alpha_c|),
 \qquad
 \kappa_3(\alpha,b)=\kappa_3^c+o(1).
\]
At a fixed point $z=e^x$, one has
\[
 \partial_x g_{\alpha,b}(x)
 =\frac{e^x f_{\alpha,b}'(e^x)}{f_{\alpha,b}(e^x)}
 =f_{\alpha,b}'(e^x).
\]
Substitution of \cref{eq:x-scaling} therefore gives \cref{eq:pitchfork-multiplier}.  The side on which $x^2>0$ and the local stability assertions follow immediately.
\end{proof}

\begin{theorem}[Reflected flip normal form, multiplier, and staggered order parameter]\label{thm:flip-normal-form}
Retain the notation $f_{\alpha,b}$ and $g_{\alpha,b}$ from \cref{thm:normal-form}.  Let $\alpha_c=\log a_c(b)>0$ and put $\alpha_-=-\alpha_c$.  Let $\kappa_3^c=\kappa_3(\alpha_c,b)$ and assume $\kappa_3^c\ne0$.  At the reflected point $\alpha_-$, write
\[
 \kappa_3^-:=\kappa_3(\alpha_-,b)=-\kappa_3^c,
 \qquad
 \Var_-(M)=\Var_c(M).
\]
The nonzero small solutions of the reciprocal two-cycle equation
\begin{equation}
 g_{\alpha,b}(x)=-x
\label{eq:reciprocal-cycle-equation}
\end{equation}
satisfy
\begin{equation}
 x_\pm^2
 =-\frac{24\Var_c(M)}{\kappa_3^-}(\alpha-\alpha_-)
  +o(|\alpha-\alpha_-|).
\label{eq:flip-x-scaling}
\end{equation}
They are opposite, $x_-=-x_+$, and form one prime two-cycle $\{e^{x_+},e^{-x_+}\}$.  Its two generation-parity root magnetizations are opposite.  With
\[
 m_{\mathrm{stag}}:=\frac{m_0-m_1}{2}=\tanh(x_+/2),
\]
one has
\begin{equation}
 m_{\mathrm{stag}}^2
 =-\frac{6\Var_c(M)}{\kappa_3^-}(\alpha-\alpha_-)
  +o(|\alpha-\alpha_-|).
\label{eq:flip-m-scaling}
\end{equation}
The multiplier of the second iterate along this cycle is
\begin{equation}
 \mu_2(\alpha)
 :=f_{\alpha,b}'(e^{x_+})f_{\alpha,b}'(e^{-x_+})
 =1+4\Var_c(M)(\alpha-\alpha_-)
  +o(|\alpha-\alpha_-|).
\label{eq:flip-multiplier}
\end{equation}
If $\kappa_3^c<0$, then $\kappa_3^->0$, the cycle exists for $\alpha<\alpha_-$, and $0<\mu_2(\alpha)<1$ sufficiently close to the threshold; this is the reflected supercritical flip bifurcation.  If $\kappa_3^c>0$, the local cycle lies on the side $\alpha>\alpha_-$ and is repelling, corresponding to a subcritical flip.
\end{theorem}

\begin{proof}
Replacing $a$ by $a^{-1}$ interchanges $P_k$ and $Q_k$, hence
\begin{equation}
 f_{-\alpha,b}(z)=\frac{1}{f_{\alpha,b}(z)},
 \qquad
 g_{-\alpha,b}(x)=-g_{\alpha,b}(x).
\label{eq:alpha-reflection}
\end{equation}
The tilted distribution at $-\alpha$ is the reflection of the one at $\alpha$, so its odd cumulants change sign and its even cumulants are unchanged.  Define
\[
 H(x,\alpha)=g_{\alpha,b}(x)+x.
\]
This is odd and analytic, and near $(0,\alpha_-)$ it has the form
\[
 H(x,\alpha)
 =x\left[\kappa_1(\alpha,b)+1
          +\frac{\kappa_3(\alpha,b)}{24}x^2+O(x^4)\right].
\]
Since $\partial_\alpha\kappa_1=\Var(M)>0$ and $\kappa_3^-\ne0$, the implicit-function theorem applied to $x^2$ gives \cref{eq:flip-x-scaling}.  A nonzero solution of \cref{eq:reciprocal-cycle-equation} obeys $g_{\alpha,b}(-x)=x$ by oddness, so $e^x$ and $e^{-x}$ are interchanged and form a prime two-cycle.  The identities $m_0=\tanh(x/2)$ and $m_1=-m_0$ give \cref{eq:flip-m-scaling}.

For the multiplier, write $\varepsilon=\alpha-\alpha_-$.  The cumulant expansion and \cref{eq:flip-x-scaling} give
\[
 \partial_x g_{\alpha,b}(x_+)
 =-1-2\Var_c(M)\varepsilon+o(|\varepsilon|).
\]
Because $g_{\alpha,b}$ is odd, its derivative is even.  Moreover, along a two-cycle the logarithmic-coordinate Jacobian factors telescope, so
\[
 f_{\alpha,b}'(e^{x_+})f_{\alpha,b}'(e^{-x_+})
 =\partial_x g_{\alpha,b}(x_+)\,\partial_x g_{\alpha,b}(-x_+)
 =\bigl(\partial_x g_{\alpha,b}(x_+)\bigr)^2.
\]
Squaring the preceding expansion proves \cref{eq:flip-multiplier}; the stability and bifurcation assertions follow from the side on which \cref{eq:flip-x-scaling} is positive.
\end{proof}

\begin{corollary}[Unfrustrated supercritical pitchfork and flip]\label{cor:unfrustrated-normal}
At $b=1$, the upper and lower critical points are supercritical for every $k\ge2$.  At the upper point,
\[
 \kappa_3^c=-2\left(1-\frac{1}{k^2}\right)<0,
\]
and
\begin{equation}
 x_\pm^2=12k(\alpha-\alpha_c)+o(|\alpha-\alpha_c|),
 \qquad
 m_{\mathrm{root},\pm}^2=3k(\alpha-\alpha_c)+o(|\alpha-\alpha_c|).
\label{eq:unfrustrated-scaling}
\end{equation}
At the lower point $\alpha_-=-\alpha_c$, the reciprocal period-two branch satisfies
\begin{equation}
 m_{\mathrm{stag}}^2
 =3k(\alpha_- -\alpha)+o(|\alpha-\alpha_-|)
 \qquad(\alpha\uparrow\alpha_-\text{ from below}).
\label{eq:unfrustrated-flip-scaling}
\end{equation}
\end{corollary}

\begin{proof}
At $b=1$ and upper criticality, $M$ is a sum of $k$ independent $\{\pm1\}$ variables with single-spin mean $1/k$.  Direct cumulant addition gives
\[
 \Var_c(M)=\frac{k^2-1}{k},
 \qquad
 \kappa_3^c=-2\left(1-\frac1{k^2}\right).
\]
Substitution into \cref{eq:x-scaling,eq:m-scaling} proves the upper scaling.  The lower scaling follows from \cref{thm:flip-normal-form} and the reflection identities in \cref{eq:alpha-reflection}.
\end{proof}

\subsection{\texorpdfstring{Exact global classification for $k=2$}{Exact global classification for k=2}}

\begin{theorem}[Exact order-two criterion and closed roots]\label{thm:k2-exact}
Let $k=2$, $a,b>0$, and $J_3=h=0$.  The fixed-point equation has exactly three distinct positive solutions if and only if
\begin{equation}
 a^4b^2-2a^2-3b^2>0.
\label{eq:k2-exact-condition}
\end{equation}
Otherwise $z=1$ is the only distinct positive fixed point.  At equality, $z=1$ is a triple root of $P_2(z)-zQ_2(z)$.

Define
\begin{equation}
 S=a^4-1-\frac{2a^2}{b^2}.
\label{eq:k2-S}
\end{equation}
In the ordered region $S>2$, the nontrivial roots and root magnetizations are
\begin{align}
 z_\pm&=\frac{S\pm\sqrt{S^2-4}}{2},
 &z_-z_+&=1,
\label{eq:k2-roots}\\
 m_{\mathrm{root},\pm}
 &=\pm\sqrt{\frac{S-2}{S+2}}.
\label{eq:k2-magnetization}
\end{align}
The exact critical curve is
\begin{equation}
 a_c(b)=\frac{\sqrt{1+\sqrt{1+3b^4}}}{b}.
\label{eq:k2-critical-closed}
\end{equation}
\end{theorem}

\begin{proof}
From \cref{eq:k2-map} with $\eta=\lambda=1$,
\begin{equation}
 P_2(z)-zQ_2(z)
 =-(z-1)\left[b^2z^2+(b^2+2a^2-a^4b^2)z+b^2\right].
\label{eq:k2-factorization}
\end{equation}
After division by $b^2$, the quadratic is $z^2-Sz+1$.  It has a distinct positive reciprocal pair exactly when $S>2$, which is equivalent to \cref{eq:k2-exact-condition}; at $S=2$ it equals $(z-1)^2$.  Equations~\cref{eq:k2-roots,eq:k2-magnetization} follow from $z+z^{-1}=S$ and
\[
 \left(\frac{z-1}{z+1}\right)^2
 =\frac{z+z^{-1}-2}{z+z^{-1}+2}.
\]
Solving the quadratic equation in $a^2$ defined by equality in \cref{eq:k2-exact-condition} gives \cref{eq:k2-critical-closed}.
\end{proof}

\begin{corollary}[Order-two local scaling]\label{cor:k2-scaling}
Along the $k=2$ critical curve,
\[
 \kappa_3^c=-\frac{12}{a_c^4-1}<0,
 \qquad
 \Var_c(M)=\frac{a_c^4+3}{a_c^4-1}.
\]
Therefore the pitchfork is supercritical for every $b>0$, and
\[
 m_{\mathrm{root},\pm}^2
 =\frac{a_c^4+3}{2}(\alpha-\alpha_c)
 +o(|\alpha-\alpha_c|).
\]
\end{corollary}

\begin{proof}
For $k=2$, the critical distribution is supported on $M\in\{-2,0,2\}$.  Substitution of the critical identity
\[
 a_c^4b^2-2a_c^2-3b^2=0
\]
into the normalized second and third central moments gives
\[
 \Var_c(M)=\frac{a_c^4+3}{a_c^4-1},
 \qquad
 \kappa_3^c=-\frac{12}{a_c^4-1}.
\]
The stated magnetization scaling follows from \cref{eq:m-scaling}.
\end{proof}

\subsection{\texorpdfstring{Exact global classification for $k=3$}{Exact global classification for k=3}}

\begin{theorem}[Exact order-three criterion and closed roots]\label{thm:k3-exact}
Let $k=3$, $a,b>0$, and $J_3=h=0$.  The fixed-point equation has exactly three distinct positive solutions if and only if
\begin{equation}
 \Delta_3(a,b):=a^6b^4-3a^2-2b^4>0.
\label{eq:k3-exact-condition}
\end{equation}
Otherwise $z=1$ is the only distinct positive fixed point.  At equality, $z=1$ is a triple root of $P_3(z)-zQ_3(z)$.

Define
\begin{equation}
 S_3=a^6-\frac{3a^2}{b^4}.
\label{eq:k3-S}
\end{equation}
In the ordered region $S_3>2$, the nontrivial roots and root magnetizations are
\begin{align}
 z_\pm&=\frac{S_3\pm\sqrt{S_3^2-4}}{2},
 &z_-z_+&=1,
\label{eq:k3-roots}\\
 m_{\mathrm{root},\pm}
 &=\pm\sqrt{\frac{S_3-2}{S_3+2}}.
\label{eq:k3-magnetization}
\end{align}
\end{theorem}

\begin{proof}
A direct expansion gives
\begin{equation}
 P_3(z)-zQ_3(z)
 =(1-z^2)\left[
 a^{-3}b^3(1+z^2)
 +(3a^{-1}b^{-1}-a^3b^3)z
 \right].
\label{eq:k3-factorization}
\end{equation}
The factor $1-z^2$ contributes the physical root $z=1$ and the nonphysical negative root $z=-1$.  After division of the bracket by $a^{-3}b^3$, the remaining factor is
\[
 z^2-S_3z+1.
\]
It has a distinct positive reciprocal pair exactly when $S_3>2$, which is equivalent to \cref{eq:k3-exact-condition}.  At $S_3=2$ it equals $(z-1)^2$, so $z=1$ has multiplicity three.  The formulas for the roots and magnetizations follow as in \cref{thm:k2-exact}.
\end{proof}

\begin{corollary}[Order-three local scaling]\label{cor:k3-scaling}
Along the $k=3$ critical curve,
\begin{equation}
 \kappa_3^c=-\frac{48}{(a_c^2-1)(a_c^2+1)^3}<0,
 \qquad
 \Var_c(M)=\frac{8(a_c^4-a_c^2+1)}{(a_c^2-1)(a_c^2+1)^2}.
\label{eq:k3-critical-moments}
\end{equation}
Hence the pitchfork is supercritical for every $b>0$, and
\begin{equation}
 m_{\mathrm{root},\pm}^2
 =(a_c^6+1)(\alpha-\alpha_c)
 +o(|\alpha-\alpha_c|).
\label{eq:k3-scaling}
\end{equation}
\end{corollary}

\begin{proof}
For $k=3$, $M\in\{-3,-1,1,3\}$.  Substitution of the critical relation
\[
 a_c^6b^4-3a_c^2-2b^4=0
\]
into the normalized moments gives \cref{eq:k3-critical-moments}.  Applying \cref{eq:m-scaling} and simplifying
\[
 -\frac{6\Var_c(M)}{\kappa_3^c}=a_c^6+1
\]
gives \cref{eq:k3-scaling}.
\end{proof}

\subsection{Exact period-two classifications for \texorpdfstring{$k=2$ and $k=3$}{k=2 and k=3}}\label{sec:exact-period-two}

\begin{theorem}[Exact low-order period-two criteria]\label{thm:exact-period-two-low}
Assume $J_3=h=0$.

\textup{(i)} For $k=2$, define
\begin{equation}
 \Pi_2(a,b)=b^2-2a^2-3a^4b^2,
 \qquad
 S_2^{(2)}=\frac{b^2-a^4b^2-2a^2}{a^4b^2}.
\label{eq:k2-period-quantities}
\end{equation}
There is exactly one prime positive period-two orbit if and only if $\Pi_2(a,b)>0$.  Its two points are
\begin{equation}
 u_\pm=\frac{S_2^{(2)}\pm\sqrt{(S_2^{(2)})^2-4}}{2},
 \qquad u_-u_+=1.
\label{eq:k2-period-roots}
\end{equation}
The two generation-parity magnetizations are $\pm m_{\mathrm{stag},2}$, where
\begin{equation}
 m_{\mathrm{stag},2}
 =\sqrt{\frac{S_2^{(2)}-2}{S_2^{(2)}+2}}.
\label{eq:k2-period-magnetization}
\end{equation}

\textup{(ii)} For $k=3$, define
\begin{equation}
 \Pi_3(a,b)=b^4-3a^4-2a^6b^4,
 \qquad
 S_3^{(2)}=\frac{b^4-3a^4}{a^6b^4}.
\label{eq:k3-period-quantities}
\end{equation}
There is exactly one prime positive period-two orbit if and only if $\Pi_3(a,b)>0$.  Its two points are
\begin{equation}
 u_\pm=\frac{S_3^{(2)}\pm\sqrt{(S_3^{(2)})^2-4}}{2},
 \qquad u_-u_+=1.
\label{eq:k3-period-roots}
\end{equation}
The two generation-parity magnetizations are $\pm m_{\mathrm{stag},3}$, where
\begin{equation}
 m_{\mathrm{stag},3}
 =\sqrt{\frac{S_3^{(2)}-2}{S_3^{(2)}+2}}.
\label{eq:k3-period-magnetization}
\end{equation}

In both cases the cycle points are interchanged by $f_k$, the orbit generates exactly two parity-shifted \(\PBLGM\)s through \cref{cor:period-two-measures}, and equality $\Pi_k=0$ is the flip threshold $f_k'(1)=-1$ at which the two cycle points merge with $z=1$.
\end{theorem}

\begin{proof}
For $k=2$, after clearing the positive denominator of $f_2^{\circ2}(z)-z$, the numerator factors as the fixed-point numerator times a positive parameter factor and
\begin{equation}
 H_2(z)=a^4b^2(z^2+1)+(a^4b^2+2a^2-b^2)z.
\label{eq:k2-period-factor}
\end{equation}
The non-fixed positive roots therefore solve $z^2-S_2^{(2)}z+1=0$.  They form a distinct positive reciprocal pair exactly when $S_2^{(2)}>2$, which is equivalent to $\Pi_2(a,b)>0$.

For $k=3$, the corresponding numerator factors as the fixed-point numerator times
\begin{equation}
 H_3(z)=a^6b^4(z^2+1)+(3a^4-b^4)z
\label{eq:k3-period-factor}
\end{equation}
and a reciprocal quartic
\begin{equation}
 G_3(z)=A_3(z^4+1)+B_3(z^3+z)+C_3z^2,
\label{eq:k3-positive-quartic}
\end{equation}
where
\begin{align*}
 A_3&=a^{12}b^8+3a^8b^4+3a^4b^4+b^8,\\
 B_3&=6a^{10}b^4+2a^6b^8+18a^6+6a^2b^4,\\
 C_3&=6a^8b^4+18a^8+6a^4b^4+18a^4.
\end{align*}
All coefficients of $G_3$ are strictly positive, so it has no positive zero.  Hence the only possible prime positive cycle points solve $z^2-S_3^{(2)}z+1=0$, and they form a distinct positive reciprocal pair exactly when $S_3^{(2)}>2$, equivalently $\Pi_3(a,b)>0$.

Each strict inequality forces $a<1$, so $f_k$ is strictly decreasing and $z=1$ is its unique fixed point.  Consequently the two non-unit roots cannot be fixed individually and must be exchanged by $f_k$.  For either reciprocal pair,
\[
 \left(\frac{u_+-1}{u_++1}\right)^2
 =\frac{u_++u_+^{-1}-2}{u_++u_+^{-1}+2},
\]
which gives \cref{eq:k2-period-magnetization,eq:k3-period-magnetization}.  The equality cases are exactly the reciprocal critical equations $a^{-1}=a_c(b)$.
\end{proof}

\begin{table}[htbp]
\centering
\caption{Exact homogeneous boundary-law regimes for $k=2$ and $k=3$ in the symmetric zero-field model.}
\label{tab:exact-low-order-regimes}
\renewcommand{\arraystretch}{1.25}
\begin{tabularx}{\textwidth}{@{}>{\centering\arraybackslash}p{0.20\textwidth}>{\raggedright\arraybackslash}X>{\raggedright\arraybackslash}X@{}}
\toprule
Parameter regime & Positive fixed points & Prime positive period-two orbits \\
\midrule
$a>a_c(b)$ & Exactly three: $z_-,1,z_+$ & None, because $f_k$ is increasing \\
$a_c(b)^{-1}<a<a_c(b)$ & Exactly one: $z=1$ & None \\
$0<a<a_c(b)^{-1}$ & Exactly one: $z=1$ & One reciprocal orbit $\{u_-,u_+\}$ \\
\bottomrule
\end{tabularx}
\end{table}

\section{Explicit critical equations, exact phase consequences, and physical paths}\label{sec:critical-data}

After clearing the lowest power of $b$, the local ferromagnetic-instability equations are listed in \cref{tab:critical-polynomials}.

\begin{table}[htbp]
\centering
\caption{Local ferromagnetic-instability polynomials for $J_3=h=0$.}
\label{tab:critical-polynomials}
\small
\renewcommand{\arraystretch}{1.25}
\begin{tabularx}{\textwidth}{@{}c>{\raggedright\arraybackslash}X@{}}
\toprule
$k$ & $\widetilde{\Ccrit}_k^{(+)}(a,b)=0$ \\
\midrule
2 & $a^4b^2-2a^2-3b^2=0$ \\
3 & $2a^6b^4-6a^2-4b^4=0$ \\
4 & $3a^8b^8+4a^6b^2-6a^4-12a^2b^2-5b^8=0$ \\
5 & $4a^{10}b^{12}+10a^8b^4-20a^4-20a^2b^4-6b^{12}=0$ \\
6 & $5a^{12}b^{18}+18a^{10}b^8+15a^8b^2-20a^6-45a^4b^2-30a^2b^8-7b^{18}=0$ \\
7 & $6a^{14}b^{24}+28a^{12}b^{12}+42a^{10}b^4-70a^6-84a^4b^4-42a^2b^{12}-8b^{24}=0$ \\
\bottomrule
\end{tabularx}
\end{table}

At $b=0.6$, numerical solution gives \cref{tab:numerics}.  These percentages refer to that specific value of $b$ and are not universal upper bounds.

\begin{table}[htbp]
\centering
\caption{Shift of the local ferromagnetic-instability threshold at $b=0.6$.}
\label{tab:numerics}
\begin{tabular}{@{}cccc@{}}
\toprule
$k$ & $a_c(1)$ & $a_c(0.6)$ & Relative increase \\
\midrule
2 & $1.7320508$ & $2.4599422$ & $42.0248\%$ \\
3 & $1.4142136$ & $2.2031532$ & $55.7865\%$ \\
4 & $1.2909944$ & $2.0605154$ & $59.6068\%$ \\
\bottomrule
\end{tabular}
\end{table}

The local combinatorics explain the trend: one parent star contains $k$ parent--child bonds but $\binom{k}{2}$ sibling bonds.  The exact sensitivity \cref{eq:unfrustrated-slope} makes this statement quantitative at $b=1$.

\begin{figure}[htbp]
\centering
\includegraphics[width=\textwidth]{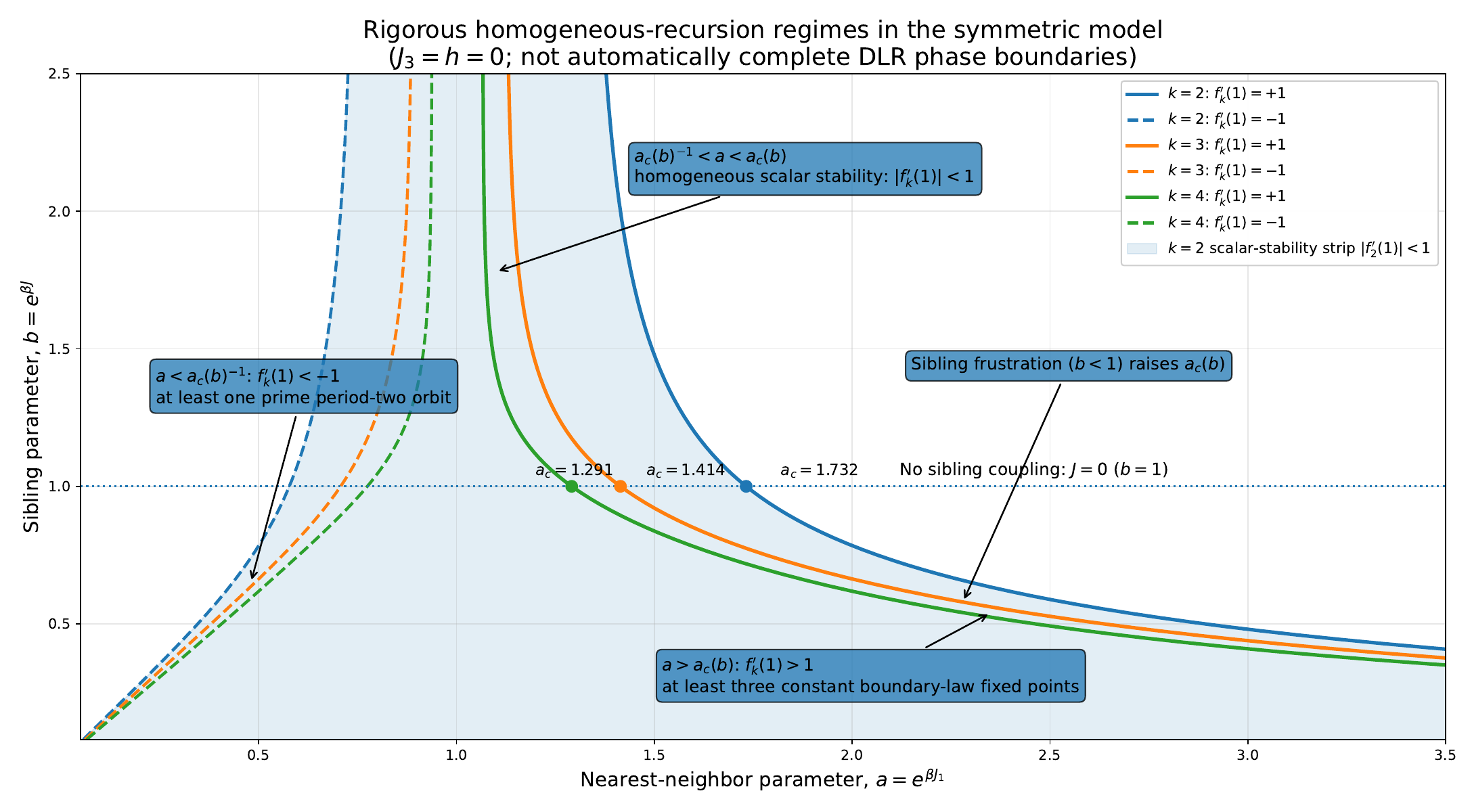}
\caption{Homogeneous-recursion regimes for the symmetric fixed point $z=1$.  The solid curves are $a=a_c(b)$, where $f_k'(1)=+1$; the dashed curves are their reciprocal branches, where $f_k'(1)=-1$.  The shaded strip is shown for $k=2$ only.  To the right of a solid curve, \cref{thm:three-sufficient} guarantees at least three positive constant boundary-law fixed points; for $k=2,3$ there are exactly three.  To the left of a dashed curve, \cref{thm:period-two} guarantees a prime period-two orbit; for $k=2,3$, \cref{thm:exact-period-two-low} gives exactly one reciprocal orbit and two parity-shifted periodic boundary-law Gibbs measures.  These are homogeneous boundary-law results, not automatically a complete classification of all DLR phases.}
\label{fig:critical-curves}
\end{figure}

\subsection{Phase transitions along fixed-coupling temperature paths}\label{sec:physical-paths}

The $(a,b)$ diagram treats the dimensionless couplings as independent.  For fixed microscopic couplings with $J_1\ne0$, define
\begin{equation}
 A_\beta=e^{\beta|J_1|},
 \qquad
 b_\beta=e^{\beta J},
 \qquad
 a_\beta=A_\beta^{\operatorname{sgn}(J_1)}.
\label{eq:physical-path-A}
\end{equation}
The local ferromagnetic threshold for $J_1>0$ and the local flip threshold for $J_1<0$ are both described by
\begin{equation}
 A_\beta=a_c(b_\beta).
\label{eq:physical-critical-A}
\end{equation}

\begin{theorem}[Fixed-coupling temperature paths]\label{thm:physical-temperature-paths}
Assume $J_3=h=0$ and $J_1\ne0$.

\textup{(i)} If $J\ge0$, there is a unique $\beta_c>0$ satisfying \cref{eq:physical-critical-A}.  For $0<\beta<\beta_c$, the symmetric fixed point is homogeneously scalar-stable.  For $\beta>\beta_c$:
\begin{itemize}[leftmargin=2em]
\item if $J_1>0$, the fixed-point equation has at least three positive solutions and hence at least three distinct \(\CBLGM\)s;
\item if $J_1<0$, the recurrence has a prime period-two orbit and hence two parity-shifted \(\PBLGM\)s.
\end{itemize}
For $k=2,3$, these statements are exact: below $\beta_c$ there is one positive fixed point and no prime positive two-cycle; above $\beta_c$ there are exactly three fixed points when $J_1>0$, or exactly one prime positive two-cycle when $J_1<0$.

\textup{(ii)} If $J<0$, then
\begin{equation}
 \frac{A_\beta}{a_c(b_\beta)}
 \sim\frac{1}{\gamma_k}
       e^{\beta(|J_1|-|J|)}
 \qquad(\beta\to\infty),
\label{eq:physical-low-T-ratio}
\end{equation}
with $\gamma_k$ from \cref{eq:gamma-k}.  Therefore $|J_1|>|J|$ guarantees at least one crossing of the local critical curve and places the sufficiently low-temperature model in the coexistence region when $J_1>0$, or in the period-two region when $J_1<0$.  If $|J_1|\le|J|$, the sufficiently low-temperature path lies on the scalar-stable side of the corresponding critical branch; for arbitrary $k$, intermediate-temperature reentrance is not excluded by this statement.

\textup{(iii)} For $k=2$ and $k=3$ with $J<0$, the classification is global: a transition occurs if and only if $|J_1|>|J|$, and in that case the critical inverse temperature is unique.  If $|J_1|\le|J|$, no positive-temperature fixed-point coexistence transition occurs for $J_1>0$, and no prime period-two transition occurs for $J_1<0$.
\end{theorem}

\begin{proof}
If $J\ge0$, then $A_\beta$ is strictly increasing, $b_\beta$ is nondecreasing, and $a_c(b_\beta)$ is nonincreasing.  At $\beta=0$, $A_0=1<a_c(1)$, whereas $A_\beta\to\infty$ and \cref{eq:ac-large-b} keeps $a_c(b_\beta)$ bounded.  Hence there is exactly one crossing.  The phase consequences follow from \cref{cor:stability-strip,thm:three-sufficient,thm:period-two}; the exact low-order statements follow from \cref{thm:k2-exact,thm:k3-exact,thm:exact-period-two-low}.

If $J<0$, then $b_\beta\downarrow0$, and \cref{eq:ac-small-b} gives
\[
 a_c(b_\beta)\sim\gamma_k e^{\beta|J|},
\]
which proves \cref{eq:physical-low-T-ratio} and the arbitrary-$k$ conclusions.

For the exact low-order statement, put $r=|J|/|J_1|$ and $x=A_\beta^2>1$.  For $k=2$, the relevant exact inequality, for either the fixed-point or reciprocal period-two branch, is equivalent to
\begin{equation}
 \Psi_2(x):=x^2-2x^{r+1}-3>0.
\label{eq:Psi2-path}
\end{equation}
For $k=3$, it is equivalent to
\begin{equation}
 \Psi_3(x):=x^3-3x^{2r+1}-2>0.
\label{eq:Psi3-path}
\end{equation}
If $r\ge1$, then $\Psi_2'(x)<0$ and $\Psi_3'(x)<0$ for all $x>1$, while both functions equal $-4$ at $x=1$; hence neither can become positive.  If $0\le r<1$, each derivative has at most one zero on $(1,\infty)$, the function is initially nonpositive, and the leading positive power dominates as $x\to\infty$.  Thus each equation has exactly one root and its inequality holds precisely beyond that root.
\end{proof}

\begin{corollary}[No sibling coupling]\label{cor:physical-unfrustrated}
If $J=0$ and $J_1\ne0$, the unique local critical inverse temperature is
\begin{equation}
 \beta_c=\frac{1}{2|J_1|}\log\frac{k+1}{k-1}.
\label{eq:physical-beta-c-unfrustrated}
\end{equation}
For $J_1>0$, \cref{thm:three-sufficient} guarantees constant-boundary-law coexistence for $\beta>\beta_c$; for $J_1<0$, \cref{thm:period-two} guarantees a period-two orbit for $\beta>\beta_c$.  These conclusions are exact for $k=2,3$ within the constant and generation-period-two boundary-law classes.
\end{corollary}

\section{Ternary asymmetry}\label{sec:asymmetric}

\subsection{Combined spin-flip and ternary-coupling reversal}

At zero field, the pair terms are invariant under a global spin flip, whereas the ternary term changes sign:
\[
 H_{J_3}(-\sigma)=H_{-J_3}(\sigma).
\]

\begin{proposition}[Combined reciprocal symmetry]\label{prop:combined-symmetry}
At $h=0$,
\begin{equation}
 Q_{k,\eta}(z)=z^kP_{k,\eta^{-1}}(z^{-1}),
 \qquad
 f_{k,\eta,1}(z^{-1})
 =\frac{1}{f_{k,\eta^{-1},1}(z)}.
\label{eq:combined-symmetry}
\end{equation}
Only for $\eta=1$ is this a reciprocal symmetry of one and the same map.
\end{proposition}

Consequently, $z=1$ is generally not a zero-field fixed point when $J_3\ne0$, and the symmetric critical polynomials \cref{eq:critical-laurent} do not apply to the full ternary model.

\subsection{Monotonicity regions}

\begin{proposition}[Sufficient monotonicity regions for $J_3\ne0$]\label{prop:eta-monotonicity}
Let
\[
 A_\eta=\max\{\eta,\eta^{-1}\}^{k-1}.
\]
For any $b,\lambda,z>0$:
\begin{enumerate}[label=\textup{(\roman*)}]
\item if $a>A_\eta$, then $f_{k,\eta,\lambda}'(z)>0$;
\item if $0<a<A_\eta^{-1}$, then $f_{k,\eta,\lambda}'(z)<0$.
\end{enumerate}
Between these sufficient regions the derivative can change sign.
\end{proposition}

\begin{proof}
With the general coefficients $p_t$ and $q_t$ from \cref{eq:P-def,eq:Q-def}, the paired derivative formula \cref{eq:derivative-pairing} remains valid.  For $s>t$,
\begin{align*}
 p_sq_t-p_tq_s
={}&\binom{k}{s}\binom{k}{t}b^{W_s+W_t}
 \\[-1mm]
&\times\left[
 (a\eta^{s+t-k})^{2(s-t)}
 -(a\eta^{s+t-k})^{-2(s-t)}
 \right].
\end{align*}
The exponent $s+t-k$ ranges between $-(k-1)$ and $k-1$.  Hence $a>A_\eta$ makes every bracket positive, while $a<A_\eta^{-1}$ makes every bracket negative.
\end{proof}

\begin{example}[A derivative sign change in the intermediate region]\label{ex:eta-sign-change}
Take
\[
 k=2,\qquad a=b=\lambda=1,\qquad \eta=2.
\]
Here $A_\eta=2$, so $a$ lies between the two sufficient monotonicity regions.  Formula~\eqref{eq:k2-map} becomes
\[
 f_{2,2,1}(z)=\frac{4+2z+4z^2}{1+8z+z^2},
 \qquad
 f_{2,2,1}'(z)=\frac{30(z^2-1)}{(1+8z+z^2)^2}.
\]
Thus the derivative is negative on $(0,1)$ and positive on $(1,\infty)$.  This verifies that, outside the sufficient regions of \cref{prop:eta-monotonicity}, the derivative need not have a constant sign.
\end{example}

\subsection{Weak ternary-coupling response}

Let $\gamma=\log\eta$ and retain $h=0$.  At $\gamma=0$, use the symmetric distribution \cref{eq:tilted-distribution} and write $W=(M^2-k)/2$.

\begin{theorem}[First-order displacement under a weak ternary interaction]\label{thm:weak-eta}
Fix $a,b>0$ away from the symmetric local critical curve, so that $\E[M]\ne1$.  There is an analytic fixed-point branch $z_*(\gamma)=e^{x_*(\gamma)}$ near $\gamma=0$ with $x_*(0)=0$, and
\begin{equation}
 \left.\frac{\dd\log z_*}{\dd\gamma}\right|_{\gamma=0}
 =\frac{2\E[W]}{1-\E[M]}.
\label{eq:weak-eta-response}
\end{equation}
\end{theorem}

\begin{proof}
Set
\[
 F(x,\gamma)=\log f_{k,e^\gamma,1}(e^x)-x.
\]
At $(0,0)$, $F=0$.  Direct differentiation of the numerator and denominator sums gives
\[
 F_x(0,0)=\E[M]-1,
 \qquad
 F_\gamma(0,0)=2\E[W].
\]
The implicit-function theorem applies because $F_x(0,0)\ne0$, and
$x_*'(0)=-F_\gamma/F_x$, which is \cref{eq:weak-eta-response}.
\end{proof}

\subsection{A concrete loss of the symmetric fixed point}

For
\[
 k=2,\qquad a=\frac32,\qquad b=1,\qquad \eta=2,\qquad \lambda=1,
\]
\cref{eq:k2-map} gives
\[
 f_2(z)=\frac{4+\tfrac92z+\tfrac{81}{4}z^2}
 {\tfrac{81}{16}+18z+z^2},
 \qquad
 f_2(1)=\frac{92}{77}\ne1.
\]
The fixed-point equation is
\[
 16z^3-36z^2+9z-64=0,
\]
whose discriminant is $-34225200<0$.  It has exactly one real root, which is positive:
\[
 z\approx2.618548981.
\]
This rules out any universal full-ternary theorem based on a permanent fixed point at $z=1$.

\section{Nonzero field: folds, response, and an exact order-two example}\label{sec:field}

Fix $a,b,\eta$ and write
\[
 R_k(z)=\frac{P_{k,\eta}(z)}{Q_{k,\eta}(z)}.
\]
The field-dependent map is $f(z)=\lambda R_k(z)$.

\begin{proposition}[Exact fold equations]\label{prop:fold}
A positive constant boundary-law fixed point satisfies $z=\lambda R_k(z)$.  A fold candidate of the homogeneous fixed-point equation additionally satisfies $f'(z)=1$.  Eliminating $\lambda$ gives
\begin{equation}
 zR_k'(z)=R_k(z),
 \qquad
 \lambda=\frac{z}{R_k(z)}=\frac{zQ_{k,\eta}(z)}{P_{k,\eta}(z)},
 \qquad
 h=\frac{1}{2\beta}\log\lambda.
\label{eq:fold-parametric}
\end{equation}
The fold is nondegenerate if $R_k''(z)\ne0$.
\end{proposition}

\begin{proof}
For $F(z,\lambda)=\lambda R_k(z)-z$, a fold has $F=F_z=0$.  The first equation gives $\lambda=z/R_k(z)$; substitution into $F_z=0$ gives $zR_k'=R_k$.  Since $F_\lambda=R_k(z)>0$, the field parameter is transverse.  Finally, $F_{zz}=\lambda R_k''$, so $R_k''\ne0$ is the standard quadratic nondegeneracy condition.
\end{proof}

\begin{remark}[Degenerate folds and cusp candidates]
If a second coupling parameter is varied, a cusp candidate must satisfy
\[
 zR_k'(z)=R_k(z),
 \qquad
 R_k''(z)=0,
 \qquad
 \lambda=\frac{z}{R_k(z)}.
\]
A genuine nondegenerate cusp also requires $R_k'''(z)\ne0$ and a suitable rank condition for the two-parameter unfolding.  The displayed equations alone are necessary, not sufficient, for a cusp theorem.
\end{remark}

\begin{proposition}[Homogeneous root-response susceptibility]\label{prop:susceptibility}
Let $z(h)$ be a differentiable fixed-point branch with $f'(z)\ne1$, and let
\[
 m_{\mathrm{root}}=\frac{z-1}{z+1}.
\]
Then
\begin{equation}
 \chi_{\mathrm{root}}^{\mathrm{hom}}
 :=\frac{\partial m_{\mathrm{root}}}{\partial h}
 =\frac{\beta(1-m_{\mathrm{root}}^2)}{1-f'(z)},
 \qquad
 \widehat\chi_{\mathrm{root}}^{\mathrm{hom}}
 :=\frac{\partial m_{\mathrm{root}}}{\partial(\beta h)}
 =\frac{1-m_{\mathrm{root}}^2}{1-f'(z)}.
\label{eq:homogeneous-susceptibility}
\end{equation}
These are responses along the homogeneous boundary-law branch, not automatically the full infinite-volume susceptibilities.
\end{proposition}

\begin{proof}
Write $x=\log z$.  The fixed-point equation becomes
\[
 x=2\beta h+\log R_k(e^x).
\]
Differentiation gives
\[
 \frac{\partial x}{\partial h}
 =\frac{2\beta}{1-zR_k'(z)/R_k(z)}
 =\frac{2\beta}{1-f'(z)},
\]
where $z=\lambda R_k(z)$ was used.  Since $m_{\mathrm{root}}=\tanh(x/2)$, \cref{eq:homogeneous-susceptibility} follows.
\end{proof}

\begin{theorem}[Homogeneous boundary-law critical exponents]\label{thm:homogeneous-exponents}
Assume $\eta=1$ (equivalently $J_3=0$) and expand about the zero-field symmetric critical point $h=0$.  Fix $b>0$ and a supercritical nondegenerate critical point $\alpha_c=\log a_c(b)$ with $\kappa_3^c<0$.  Let $\widehat h=\beta h$.

\textup{(i)} At zero field on the ordered side,
\begin{equation}
 |m_{\mathrm{root}}|
 =\left(-\frac{6\Var_c(M)}{\kappa_3^c}\right)^{1/2}
  (\alpha-\alpha_c)^{1/2}
  +o\bigl((\alpha-\alpha_c)^{1/2}\bigr).
\label{eq:beta-half-exponent}
\end{equation}

\textup{(ii)} On the symmetric branch on the scalar-stable side,
\begin{equation}
 \widehat\chi_{\mathrm{root}}^{\mathrm{hom}}
 \sim\frac{1}{\Var_c(M)(\alpha_c-\alpha)}
 \qquad(\alpha\uparrow\alpha_c).
\label{eq:gamma-one-exponent}
\end{equation}

\textup{(iii)} At $\alpha=\alpha_c$, the small-field branch selected by the sign of $h$ satisfies
\begin{equation}
 m_{\mathrm{root}}^3
 =-\frac{6}{\kappa_3^c}\,\widehat h
  +o(|\widehat h|).
\label{eq:delta-three-exponent}
\end{equation}
Thus the homogeneous boundary-law order-parameter, response, and critical-field exponents are respectively $1/2$, $1$, and $\delta=3$.  These are scalar boundary-law exponents and are not asserted to equal exponents of every thermodynamic observable.
\end{theorem}

\begin{proof}
Part~\textup{(i)} is \cref{eq:m-scaling}.  On the symmetric branch, $m_{\mathrm{root}}=0$ and $f_k'(1)=\kappa_1$.  Since
\[
 \kappa_1(\alpha,b)
 =1+\Var_c(M)(\alpha-\alpha_c)+o(|\alpha-\alpha_c|),
\]
part~\textup{(ii)} follows from \cref{eq:homogeneous-susceptibility}.

At criticality the logarithmic fixed-point equation in a field is
\[
 0=2\widehat h+g(x)-x
  =2\widehat h+\frac{\kappa_3^c}{24}x^3+O(x^5),
 \qquad x=\log z.
\]
Writing $x=|\widehat h|^{1/3}y$ and applying the implicit-function theorem to the resulting equation for $y$ gives
\[
 x^3=-\frac{48}{\kappa_3^c}\widehat h+o(|\widehat h|).
\]
Because $m_{\mathrm{root}}=\tanh(x/2)=x/2+O(x^3)$, \cref{eq:delta-three-exponent} follows.
\end{proof}

\begin{corollary}[Unfrustrated amplitudes]\label{cor:unfrustrated-exponents}
At $b=1$,
\begin{align}
 m_{\mathrm{root}}^2
 &=3k(\alpha-\alpha_c)+o(|\alpha-\alpha_c|),
\label{eq:unfrustrated-beta-amplitude}\\
 \widehat\chi_{\mathrm{root}}^{\mathrm{hom}}
 &\sim\frac{k}{(k^2-1)(\alpha_c-\alpha)},
\label{eq:unfrustrated-gamma-amplitude}\\
 m_{\mathrm{root}}^3
 &=\frac{3k^2}{k^2-1}\widehat h+o(|\widehat h|).
\label{eq:unfrustrated-delta-amplitude}
\end{align}
\end{corollary}

\begin{corollary}[Critical scaling along a fixed-coupling temperature path]\label{cor:temperature-path-scaling}
Assume $J_3=0$, $J_1>0$, $J\ge0$, and let $\beta_c$ be the unique crossing from \cref{thm:physical-temperature-paths}.  Evaluate all moments under \cref{eq:tilted-distribution} at
\[
 \alpha_c=\beta_cJ_1,
 \qquad b_c=e^{\beta_cJ},
\]
and define
\begin{equation}
 \mathcal A_c
 :=J_1\Var_c(M)+J\Cov_c(M,W)>0.
\label{eq:temperature-transversality}
\end{equation}
If $\kappa_3^c<0$, then the zero-field ordered branch satisfies
\begin{equation}
 m_{\mathrm{root}}^2
 =-\frac{6\mathcal A_c}{\kappa_3^c}(\beta-\beta_c)
  +o(|\beta-\beta_c|)
 \qquad(\beta\downarrow\beta_c\text{ from above}).
\label{eq:temperature-order-scaling}
\end{equation}
On the symmetric branch below the transition,
\begin{equation}
 \chi_{\mathrm{root}}^{\mathrm{hom}}
 \sim\frac{\beta_c}{\mathcal A_c(\beta_c-\beta)}
 \qquad(\beta\uparrow\beta_c),
\label{eq:temperature-susceptibility-scaling}
\end{equation}
and on the critical isotherm
\begin{equation}
 m_{\mathrm{root}}^3
 =-\frac{6\beta_c}{\kappa_3^c}h+o(|h|).
\label{eq:temperature-critical-isotherm}
\end{equation}
Thus the temperature-path boundary-law exponents are again $1/2$, $1$, and $3$.  The condition $\kappa_3^c<0$ is automatic for $k=2,3$ and for the unfrustrated point at every $k$.
\end{corollary}

\begin{proof}
Along the physical path,
\[
 \frac{\dd}{\dd\beta}\E[M]
 =J_1\Var(M)+J\Cov(M,W).
\]
At the critical point this is \cref{eq:temperature-transversality}.  It is positive because $J_1>0$, $J\ge0$, $\Var(M)>0$, and \cref{thm:critical-monotone} gives $\Cov(M,W)>0$.  Replacing $\Var_c(M)(\alpha-\alpha_c)$ in the local normal form by $\mathcal A_c(\beta-\beta_c)$ gives \cref{eq:temperature-order-scaling}.  Equations~\cref{eq:temperature-susceptibility-scaling,eq:temperature-critical-isotherm} follow from \cref{eq:homogeneous-susceptibility,eq:delta-three-exponent} and $\widehat h=\beta h$, with $\beta$ replaced by $\beta_c$ in the leading term.
\end{proof}

\begin{theorem}[An exact $k=2$ scalar bistability interval]\label{thm:k2-field-example}
Let
\[
 k=2,\qquad a=2,\qquad b=1,\qquad \eta=1.
\]
Then
\begin{equation}
 R_2(z)=\left(\frac{4z+1}{z+4}\right)^2,
 \qquad
 \Lambda(z):=\frac{z}{R_2(z)}
 =\frac{z(z+4)^2}{(4z+1)^2}.
\label{eq:k2-Lambda}
\end{equation}
Set
\begin{align}
 z_{\mathrm{L}}&=\frac{13-\sqrt{105}}{8},
 &z_{\mathrm{R}}&=\frac{13+\sqrt{105}}{8},
\label{eq:fold-z-example}\\
 \lambda_{\max}&=\frac{517+7\sqrt{105}}{512},
 &\lambda_{\min}&=\frac{517-7\sqrt{105}}{512}.
\label{eq:fold-lambda-example}
\end{align}
Then $z_{\mathrm{L}}z_{\mathrm{R}}=1$ and $\lambda_{\min}\lambda_{\max}=1$.  For
\begin{equation}
 \lambda_{\min}<\lambda<\lambda_{\max},
\label{eq:bistability-interval}
\end{equation}
the fixed-point equation $z=\lambda R_2(z)$ has exactly three positive roots.  The smallest and largest roots satisfy $0<f'(z)<1$ and are attracting under scalar iteration; the middle root satisfies $f'(z)>1$ and is repelling.  At the endpoints of \cref{eq:bistability-interval}, two roots coalesce in a nondegenerate fold.
\end{theorem}

\begin{proof}
Differentiation of \cref{eq:k2-Lambda} gives
\begin{equation}
 \Lambda'(z)=\frac{(z+4)(4z^2-13z+4)}{(4z+1)^3}.
\label{eq:Lambda-derivative}
\end{equation}
The quadratic factor has the two positive roots in \cref{eq:fold-z-example}.  Therefore $\Lambda$ increases on $(0,z_{\mathrm{L}})$, decreases on $(z_{\mathrm{L}},z_{\mathrm{R}})$, and increases on $(z_{\mathrm{R}},\infty)$.  Direct substitution gives \cref{eq:fold-lambda-example}.  Since $\Lambda(0+)=0$ and $\Lambda(z)\to\infty$ as $z\to\infty$, every horizontal level strictly between the local minimum and maximum intersects the graph exactly three times.

At a fixed point, $\lambda=\Lambda(z)$ and
\[
 \Lambda'(z)=\frac{1-f'(z)}{R_2(z)}.
\]
The map is increasing because $a>1$, so the roots on increasing branches of $\Lambda$ have $0<f'(z)<1$, whereas the root on the decreasing branch has $f'(z)>1$.  Finally, \cref{eq:Lambda-derivative} has simple zeros, so the folds are nondegenerate.
\end{proof}

Numerically,
\[
 \lambda_{\min}\approx0.869670595,
 \qquad
 \lambda_{\max}\approx1.149860655,
\]
corresponding to the symmetric field interval
\[
 |h|<\frac{1}{2\beta}\log\lambda_{\max}
 \approx\frac{0.069820383}{\beta}.
\]

\begin{figure}[htbp]
\centering
\includegraphics[width=0.92\textwidth]{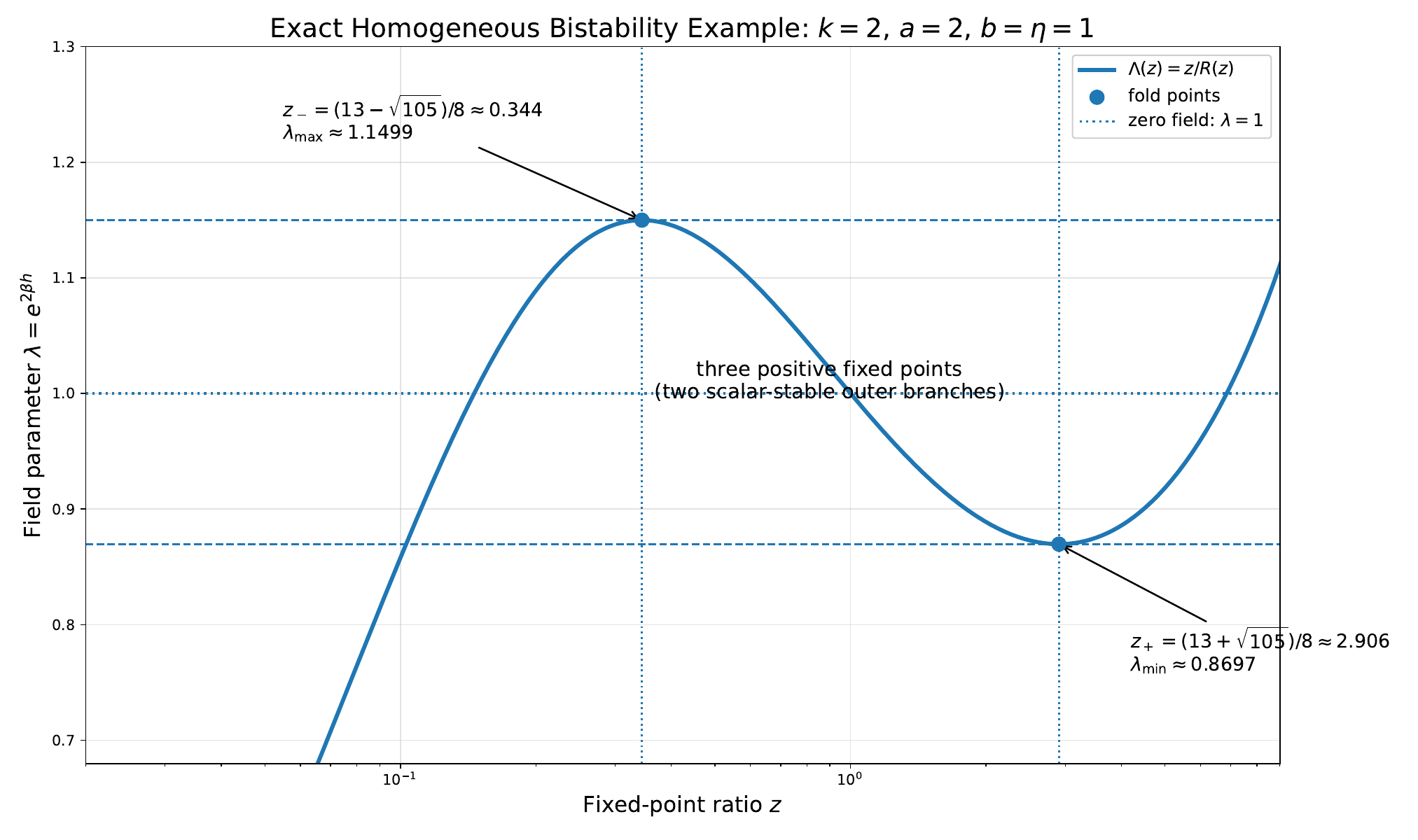}
\caption{Exact homogeneous field-bistability curve for \cref{thm:k2-field-example}.  Every horizontal level strictly between $\lambda_{\min}$ and $\lambda_{\max}$ has three positive intersections.  The two outer intersections are scalar-attracting and the middle intersection is scalar-repelling.}
\label{fig:field-bistability}
\end{figure}
\FloatBarrier

\section{Exact local-star observables}\label{sec:observables}

The scalar boundary ratio is not an isolated two-spin marginal.  Sibling interactions make the children conditionally dependent given the parent, so observables must be calculated from the complete parent-plus-$k$-children star.

For parent spin $s\in\{-1,+1\}$ and $t$ positive children, define
\begin{equation}
 \Omega_s(t;z)
 =\binom{k}{t}\lambda^{s/2}a^{sM_t}b^{W_t}\eta^{sW_t}z^t,
\label{eq:star-weight}
\end{equation}
and
\[
 Z_\star(z)=\sum_{s=\pm1}\sum_{t=0}^k\Omega_s(t;z).
\]
At a fixed point,
\[
 \frac{\sum_t\Omega_{+1}(t;z)}{\sum_t\Omega_{-1}(t;z)}
 =\lambda\frac{P_{k,\eta}(z)}{Q_{k,\eta}(z)}=z.
\]
Hence
\begin{equation}
 m_{\mathrm{root}}=\frac{z-1}{z+1}.
\label{eq:root-magnetization}
\end{equation}
The average parent--child, sibling-pair, and ternary correlations within the root star are
\begin{align}
 c_1^\star
 &=\frac{1}{kZ_\star(z)}
   \sum_{s=\pm1}\sum_{t=0}^k sM_t\,\Omega_s(t;z),
\label{eq:c1-star}\\
 c_{\mathrm{sib}}^\star
 &=\frac{1}{\binom{k}{2}Z_\star(z)}
   \sum_{s=\pm1}\sum_{t=0}^k W_t\,\Omega_s(t;z),
\label{eq:csib-star}\\
 c_3^\star
 &=\frac{1}{\binom{k}{2}Z_\star(z)}
   \sum_{s=\pm1}\sum_{t=0}^k sW_t\,\Omega_s(t;z).
\label{eq:c3-star}
\end{align}
Equivalently, these are normalized derivatives of $\log Z_\star$ with respect to $\beta J_1$, $\beta J$, and $\beta J_3$, with $z$ held fixed in the local differentiation.

For the block-Markov measure, the finite-volume entropy identity is
\begin{equation}
 H(\sigma_{V_n})
 =H(\sigma(x_0))
  +\sum_{x\in V_{n-1}}
    H\bigl(\sigma_{S(x)}\mid\sigma(x)\bigr).
\label{eq:block-entropy}
\end{equation}
A thermodynamic entropy density additionally requires a specified exhaustion and control of the level marginals.  Because the children interact directly, the conditional block entropy in \cref{eq:block-entropy} cannot generally be replaced by a sum of independent one-child entropies.

\section{Scope: scalar stability, extremality, and measure counting}\label{sec:scope}

A positive constant boundary law produces a $\CBLGM$ through \cref{prop:block-construction}.  The fixed-point analysis does not prove that every translation-invariant DLR Gibbs measure belongs to this class.

Likewise, $|f_k'(z^*)|<1$ concerns homogeneous scalar iteration.  It is not equivalent to extremality or non-reconstruction under arbitrary spatially inhomogeneous boundary perturbations.  The ordinary nearest-neighbor Ising model already shows the distinction.  In that submodel,
\[
 f_k'(1)=k\tanh(\beta J_1),
\]
whereas the free-state reconstruction threshold is
\[
 k\tanh^2(\beta J_1)=1
\]
(see Ioffe~\cite{ioffe1996}).  For $k=2$ and $\beta J_1=\log2$,
\[
 f_2'(1)=\frac65>1,
 \qquad
 \tanh(\beta J_1)=\frac35<\frac{1}{\sqrt2}.
\]
Thus homogeneous instability does not imply non-extremality, and no convex decomposition or tail-triviality statement is inferred from the scalar derivative alone.

\section{Reproducibility and symbolic verification}\label{sec:reproducibility}

The companion script \texttt{verify\_v36.py} performs the following checks:
\begin{enumerate}[label=\textup{(\roman*)}]
\item direct enumeration of all $2^k$ child configurations against the binomial sums for $k=2,\ldots,8$;
\item symbolic expansion of \cref{tab:critical-polynomials};
\item numerical verification of \cref{tab:numerics};
\item verification of the $k=2$ and $k=3$ fixed-point and period-two factorizations, including the exact staggered order parameters;
\item numerical checks of the endpoint limits in \cref{thm:critical-endpoints} and of the reflected flip scaling in \cref{thm:flip-normal-form};
\item checks of representative fixed-coupling temperature crossings and critical amplitudes;
\item verification of the exact field-fold values in \cref{thm:k2-field-example}.
\end{enumerate}
The scripts \texttt{make\_phase\_boundaries\_v36.py} and \texttt{make\_field\_bistability\_v36.py} reproduce \cref{fig:critical-curves,fig:field-bistability}.  These computations support the displayed algebra but do not replace the proofs.

\section{Conclusion}

For the specified all-sibling-pair extension, Kolmogorov consistency yields the exact arbitrary-$k$ recurrence and explicit block Gibbs constructions for both constant and generation-period-two boundary laws.  In the symmetric zero-field model, the reciprocal map has a unique local critical curve $a_c(b)$, a complete homogeneous scalar-stability strip, a finite strong-ferromagnetic-sibling endpoint, and the parity-dependent strong-frustration asymptotic $a_c(b)\sim\gamma_k/b$.

The two sides of the stability strip have different rigorous phase consequences.  For $a>a_c(b)$ there are at least three positive constant boundary-law fixed points, while for $a<a_c(b)^{-1}$ there is a prime period-two orbit and two parity-shifted periodic boundary-law Gibbs measures.  For $k=2$ and $k=3$, both statements are global and exact: the manuscript gives necessary-and-sufficient transition inequalities, closed fixed points, closed period-two points, exact uniform and staggered order parameters, and complete low-order phase tables.  The odd-cumulant expansion gives the homogeneous boundary-law exponents $1/2$, $1$, and $3$ at every nondegenerate supercritical pitchfork.  At the reflected nondegenerate lower point it gives a flip transition with staggered exponent $1/2$, and the multiplier expansion proves that the born reciprocal cycle is locally attracting in the supercritical case.

Along physical fixed-coupling temperature paths with $J_1\ne0$, nonnegative sibling coupling produces a unique crossing of the local critical curve for every branching order.  Strong antiferromagnetic sibling frustration competes on the same exponential scale as the parent--child interaction; for $k=2,3$, a transition occurs exactly when $|J_1|>|J|$.  For arbitrary $k$, the endpoint asymptotics determine the low-temperature side while leaving open possible intermediate-temperature reentrance outside the exact low-order cases.

For nonzero ternary coupling, the relevant symmetry also reverses $J_3$, and we identify parameter regions in which the recurrence remains monotone together with the linear displacement of the asymmetric fixed point.  For nonzero field, the fold equations are exact and the order-two example gives a genuine interval with two attracting homogeneous fixed points.  Throughout, boundary-law multiplicity and homogeneous scalar stability are kept distinct from extremality, reconstruction, and the classification of all DLR Gibbs measures.

\section*{Funding}
NONE

\section*{Author Contribution}
\noindent  Farrukh Mukhamedov: Supervision, Conceptualizaton, Investigation, Analysis, Revision   \\
Chin Hee Pah: First draft, Conceptualizaton, Investigation, Figures.

\section*{Data and code availability}
No external data are used.  The symbolic verification and figure-generation scripts accompanying the source reproduce the algebraic table, numerical thresholds, endpoint limits, exact order-two and order-three fixed-point and period-two factorizations, and both plotted curves.

% AUTHOR-SUPPLIED METADATA REQUIRED BEFORE SUBMISSION:
% Add verified ORCID identifiers, a journal-specific CRediT contribution
% statement, and any disclosure of symbolic, numerical, or automated tools
% required by the target journal.  These facts cannot be inferred from the
% mathematical source and are therefore intentionally not fabricated here.'

Conflict of Interest. The authors declare that they have no conflict of interest.

\end{document}